\documentclass{article}
\usepackage{spconf,amsmath,graphicx}
\usepackage{amssymb,amsfonts,bm,booktabs}
\usepackage{url}

\DeclareMathOperator{\blkdiag}{blkdiag}
\newcommand{\R}{\mathbb{R}}
\newcommand{\1}{\bm 1}

\title{GLOBALLY CERTIFIABLE FIXED-DYNAMICS INVERSE-MAP ESTIMATION \\ FOR POST-NONLINEAR VAR MODELS}

\name{Luis M. Lopez-Ramos$^\dagger$ \qquad
Antonio G. Marques$^\dagger$ \qquad
Baltasar Beferull-Lozano$^\ddagger$
\thanks{This work was supported by the Spanish AEI (AEI/10.13039/501100011033) grant PID2025-170000NB-I00, the Community of Madrid via grant IDEA-CM TEC-2024/COM-89, and the SURE-AI Center grant 357482 from the Research Council of Norway.}}
\address{\ninept $\dagger$ Signal Theory and Communications Department, Fuenlabrada School of Engineering, \\ \ninept Universidad Rey Juan Carlos, Fuenlabrada, Madrid, Spain \vspace{1mm}\\
\ninept $\ddagger$ Signal and Information Processing for Intelligent Systems (SIGIPRO) Department, \\ \ninept SURE-AI Center, SIMULA Metropolitan, Oslo, Norway 
}

\begin{document}
\ninept
\maketitle

\begin{abstract}
We study the estimation of unknown monotone observation nonlinearities in
post-nonlinear vector autoregressive (PNL-VAR) models, assuming that the VAR
coefficient matrices are held fixed at a preliminary estimate. Each inverse
observation function is represented by a monotone piecewise-linear map, while
the latent coordinates are centered and scaled to unit empirical variance.
Under these assumptions, inverse-map estimation becomes a structured
nonconvex quadratically constrained quadratic program. We use its standard
semidefinite dual to obtain an inexpensive a posteriori lower bound and,
whenever the dual gap closes, a certificate of global optimality for a
computed solution. We further show that adjacent-slope regularization can
make the monotonicity constraints inactive at the optimal value, allowing a
certificate for the relaxed problem to transfer to the original monotone
problem. Experiments illustrate this transition and show that the
validation-selected solution lies in the globally certifiable regime.
\end{abstract}

\begin{keywords}
Post-nonlinear models, Vector autoregression, Semidefinite relaxation,
Global optimality certificate, Monotone piecewise-linear functions.
\end{keywords}

%
%
%
%
%
%

\section{Introduction}
\label{sec:introduction}

Vector autoregressive (VAR) models provide a simple and interpretable
representation of multivariate temporal dependencies. Their coefficient
matrices describe how past values of the different components contribute to
future values, which makes the fitted latent dynamics accessible to standard
tools for stability analysis, temporal-dependence interpretation, and
prediction \cite{lutkepohl2005}. In many applications, however, the measured
variables need not coincide with those in which the underlying dynamics are
well described by a linear VAR model. A post-nonlinear representation
addresses this situation by assuming that a latent linear process is observed
through unknown componentwise invertible nonlinearities
\cite{taleb1999source}. This modeling idea is closely related to
block-oriented nonlinear system identification and Wiener-system
identification
\cite{giri2010block,wills2011blind,vanvaerenbergh2013blind},
while preserving a one-to-one correspondence between observed and latent
variables. It has also been used in our
previous work on post-nonlinear VAR estimation
\cite{lopez2021explainable,roy2022joint,roy2023efficient}.

In joint PNL-VAR estimation, both the VAR coefficients and the nonlinear
observation maps are unknown. Here, we study the conditional problem in which
the VAR matrices are held fixed while estimating the inverse observation maps,
which we call the \emph{fixed-dynamics inverse-map problem}. The latent
representation has a componentwise affine ambiguity, which we fix through
zero empirical mean and unit empirical variance. Each inverse map is represented
by a PWL function with fixed knots and positive segment slopes. After centering,
the latent samples depend linearly on these slopes, whereas the variance
constraints become quadratic equalities. The resulting fixed-dynamics problem
is therefore a nonconvex QCQP.

We ask whether this nonlinear update can be computed efficiently while still
determining a posteriori whether the obtained solution is globally optimal.
We use the standard semidefinite dual of the positivity-relaxed QCQP as a
lower bound: when a normalized monotone candidate attains this bound, it is
globally optimal for the fixed-VAR inverse-map problem. Adjacent-slope
regularization additionally enforces solutions that resemble constant-slope functions (for extreme values, the
subspace that corresponds to linear mappings); under a finite sign-selection condition, sufficiently strong
regularization drives the solution towards the region where all slopes are positive without the need for an explicit constraint, allowing a
relaxed certificate to transfer to the monotone problem. These guarantees are
conditional on the fixed VAR matrices and do not imply joint global
optimality.

Our contributions are therefore twofold: we formulate the fixed-VAR
inverse-map problem as a structured QCQP equipped with an a posteriori global
certificate, and we characterize when slope regularization allows that
certificate to transfer from the relaxed to the monotone problem. Numerical
results verify the predicted transition and evaluate observation-domain
prediction using the proper MMSE predictor.



\section{Post-Nonlinear Model and Fixed-Dynamics Inverse-Map Estimation}
\label{sec:model_fixedA}

\subsection{Post-nonlinear VAR model and prediction}
We consider observations $y[t]\in\R^N$ generated according to
\begin{equation}
    y[t]=f(x[t]),\qquad
    x[t]=\sum_{\ell=1}^{P}A^{(\ell)}x[t-\ell]+c+u[t],
    \label{eq:pnl_var_model}
\end{equation}
where $f=[f_1,\ldots,f_N]^\top$ acts componentwise, every $f_i$ is
continuous and strictly increasing, $c\in\R^N$ is the VAR intercept, and
$u[t]$ is a zero-mean innovation independent of the past. Hence, the inverse
map $g:=f^{-1}$ exists componentwise.

The latent representation is identifiable only up to componentwise affine
transformations. We fix its location and scale by imposing zero empirical
mean and unit empirical variance on each latent component:
\begin{equation}
    \sum_{t=0}^{T-1}x_i[t]=0,\qquad
    \frac{1}{T}\sum_{t=0}^{T-1}x_i^2[t]=1,
    \quad i=1,\ldots,N.
    \label{eq:icassp_standardization}
\end{equation}

Let
\[
\mathcal H_{t-1}
\triangleq
\sigma\{y[\tau]:\tau\leq t-1\}
\]
denote the information contained in the past observations, and define
\[
\mu[t]
\triangleq
\sum_{\ell=1}^{P}A^{(\ell)}x[t-\ell]+c.
\].
A direct plug-in predictor is
$\widetilde y[t]=f(\mu[t])$, whereas the observation-domain MMSE predictor is
\begin{equation}
    \widehat y[t]
    =\mathbb E\!\left[f(\mu[t]+u[t])\mid\mathcal H_{t-1}\right].
    \label{eq:icassp_mmse_predictor}
\end{equation}
The two generally differ because nonlinear transformation and conditional
expectation do not commute. All observation-domain NMSE values reported in
Sec.~\ref{sec:experiments} therefore use
\eqref{eq:icassp_mmse_predictor}. For the Gaussian innovations used there,
the expectation of the PWL map is evaluated analytically using standard
Gaussian hinge moments.

\subsection{Fixed-dynamics inverse-map QCQP}
We parameterize each inverse map $g_i$ by fixed knots and positive PWL slopes.
We use ramp-basis vectors $\bar z^{(i)}(y)$, and then define
\begin{equation}
    g_i(y)=a_i+s_i^\top\bar z^{(i)}(y),
    \qquad s_i\succeq\varepsilon\1,
    \label{eq:icassp_inverse_parameterization}
\end{equation}
where $\varepsilon>0$ is a small number to enforce strictly positive slopes.
Let $\bar z^{(i)}[t]\triangleq\bar z^{(i)}(y_i[t])$ and
\begin{equation}
    \mu_i^z\triangleq\frac{1}{T}\sum_{t=0}^{T-1}\bar z^{(i)}[t].
\end{equation}
The zero-mean constraint in \eqref{eq:icassp_standardization} eliminates the
inverse-map intercept exactly as
\(a_i=-(\mu_i^z)^\top s_i\). Therefore,
\begin{equation}
    x_i[t]=s_i^\top\widetilde z^{(i)}[t],\qquad
    \widetilde z^{(i)}[t]\triangleq
    \bar z^{(i)}[t]-\mu_i^z.
    \label{eq:icassp_centered_latent}
\end{equation}
Defining
\begin{equation}
    G_i\triangleq
    \sum_{t=0}^{T-1}
    \widetilde z^{(i)}[t]\widetilde z^{(i)}[t]^\top\succeq0,
    \label{eq:icassp_Gi}
\end{equation}
substitution into the unit-variance constraint in
\eqref{eq:icassp_standardization} gives, without relaxation, the quadratic
equality
\begin{equation}
    s_i^\top G_i s_i=T,\qquad i=1,\ldots,N.
    \label{eq:icassp_exact_variance}
\end{equation}

Now fix the VAR matrices at
\(\widehat A=\{\widehat A^{(\ell)}\}_{\ell=1}^{P}\) and stack
\(s=[s_1^\top,\ldots,s_N^\top]^\top\). For every \(s\), the VAR intercept
\(c\) is eliminated exactly by least squares. The resulting profiled residual
is linear in \(s\), so, with a squared adjacent-slope-difference penalty, the
conditional objective has the form
\begin{equation}
    J_\lambda(\widehat A,s)
    =s^\top H_\lambda(\widehat A)s,
    \qquad H_\lambda(\widehat A)\succeq0,
    \label{eq:icassp_quadratic_objective}
\end{equation}
where
\begin{equation}
    H_\lambda(\widehat A)
    =H_0(\widehat A)+\lambda R.
    \label{eq:icassp_H_decomposition}
\end{equation}
Here $H_0(\widehat A)$ represents the latent VAR residual sum of squares and
$R\succeq0$ is the block-diagonal quadratic form penalizing adjacent-slope
differences.
The normalized monotone inverse-map block is consequently
\begin{align}
    p_{=,+}^\star(\widehat A)
    =\min_s\quad & s^\top H_\lambda(\widehat A)s
    \label{eq:icassp_positive_qcqp}\\
    \mathrm{s.t.}\quad
    &s_i^\top G_i s_i=T,\quad i=1,\ldots,N,\nonumber\\
    &s_i\succeq\varepsilon\1,\quad i=1,\ldots,N.\nonumber
\end{align}
This is a nonconvex homogeneous QCQP because of the quadratic equalities.
Dropping only the monotonicity constraints gives the positivity-relaxed
problem
\begin{equation}
    p_=^\star(\widehat A)
    \triangleq
    \min_{\{s:\,s_i^\top G_i s_i=T\ \forall i\}}
    s^\top H_\lambda(\widehat A)s,
    \label{eq:icassp_relaxed_qcqp}
\end{equation}
which will provide the lower-bounding route used for certification in the
next section.

\section{A Posteriori Global Certification}
\label{sec:certificate}

Let $\mathcal G_i$ denote the embedding of $G_i$ into the full coordinates of
$s$, so that $s^\top\mathcal G_i s=s_i^\top G_i s_i$. The equality constraints
of \eqref{eq:icassp_relaxed_qcqp} can then be written as
$T-s^\top\mathcal G_i s=0$. Introducing unrestricted multipliers
$\nu_i\in\R$ and minimizing the Lagrangian with respect to $s$ yields the
semidefinite dual
\begin{align}
    d_=^\star(\widehat A)
    =\max_{\nu_1,\ldots,\nu_N\in\R}\quad&
    T\sum_{i=1}^{N}\nu_i
    \label{eq:icassp_equality_dual}\\
    \mathrm{s.t.}\quad&
    H_\lambda(\widehat A)
    -\sum_{i=1}^{N}\nu_i\mathcal G_i\succeq0.
    \nonumber
\end{align}

The construction above is the standard SDP relaxation of a nonconvex QCQP
obtained by lifting \(ss^\top\) and dropping the rank-one constraint
\cite{luo2010semidefinite,luo2007approximation}. Related block-normalized
quadratic problems arise in generalized canonical correlation analysis
\cite{kettenring1971canonical,fu2017scalable}, and rank-one recovery and
tightness of SDP relaxations for QCQPs have been studied under additional
structural conditions \cite{ai2011new,wang2022tightness}. In particular,
block separability of the normalization constraints and
\(H_\lambda(\widehat A)\succeq0\) alone do not guarantee exactness of the SDP
relaxation. Indeed, consider three scalar blocks with \(G_i=T=1\) and
\(H=I+\1\1^\top\succeq0\). The equality-normalized QCQP has optimal
value \(4\), whereas its SDP relaxation has value \(3\). Hence, even this
simple PSD block-normalized instance exhibits a strict relaxation gap.
The connection to exact quadratic duality is closely related to the S-lemma
\cite[App.~B.2]{boyd2004convex}\cite{polik2007survey}. Moreover,
structured multi-constraint problems
\cite{beck2006strong,zazo2021strong} deal with related problems. Our certificate, however, requires only
weak duality: any feasible point of \eqref{eq:icassp_equality_dual}
lower-bounds \(p_=^\star(\widehat A)\), and equality with a feasible candidate
certifies global optimality.

\noindent\textbf{Proposition 1.}
For any $\widehat s$ feasible for the normalized monotone problem
\eqref{eq:icassp_positive_qcqp},
\begin{equation}
    d_=^\star(\widehat A)
    \leq p_=^\star(\widehat A)
    \leq p_{=,+}^\star(\widehat A)
    \leq J_\lambda(\widehat A,\widehat s).
    \label{eq:icassp_certificate_chain}
\end{equation}
Consequently, if
\begin{equation}
    J_\lambda(\widehat A,\widehat s)
    =d_=^\star(\widehat A),
    \label{eq:icassp_zero_gap_certificate}
\end{equation}
then $\widehat s$ is a globally optimal solution of the original
fixed-$\widehat A$ monotone inverse-map block.

The certificate in Proposition~1 is separated from candidate generation. We
use a sequential convexification strategy in the spirit of standard
convex--concave procedures \cite{lipp2016variations}. In particular, starting
from \(s_k\), we replace each nonconvex normalization constraint by its
first-order equality
\begin{equation}
    2s_{i,k}^\top G_i s_i
    -s_{i,k}^\top G_i s_{i,k}
    =T,
    \qquad i=1,\ldots,N.
    \label{eq:icassp_linearized_variance}
\end{equation}
Together with $s_i\succeq\varepsilon\1$, this produces a linearly constrained
convex QP because $H_\lambda(\widehat A)\succeq0$. The linearized iterates
need not satisfy the original quadratic equalities exactly, so certification
is attempted only after the final candidate has been verified to satisfy
\eqref{eq:icassp_exact_variance} and monotonicity to the prescribed numerical
tolerance. The SDP dual is therefore solved only a posteriori, at selected
regularization values, rather than as an inner step of every inverse-map
update.

All global-optimality statements in this section are conditional on the fixed
VAR parameters $\widehat A$. They make no claim of joint global optimality
with respect to simultaneous changes in the VAR coefficients and inverse
maps.

\section{Regularization-Induced Positivity}
\label{sec:eventual_positivity}

%
%
%
%
%
%

\begin{figure}[t]
\centering
\includegraphics[width=0.82\columnwidth]{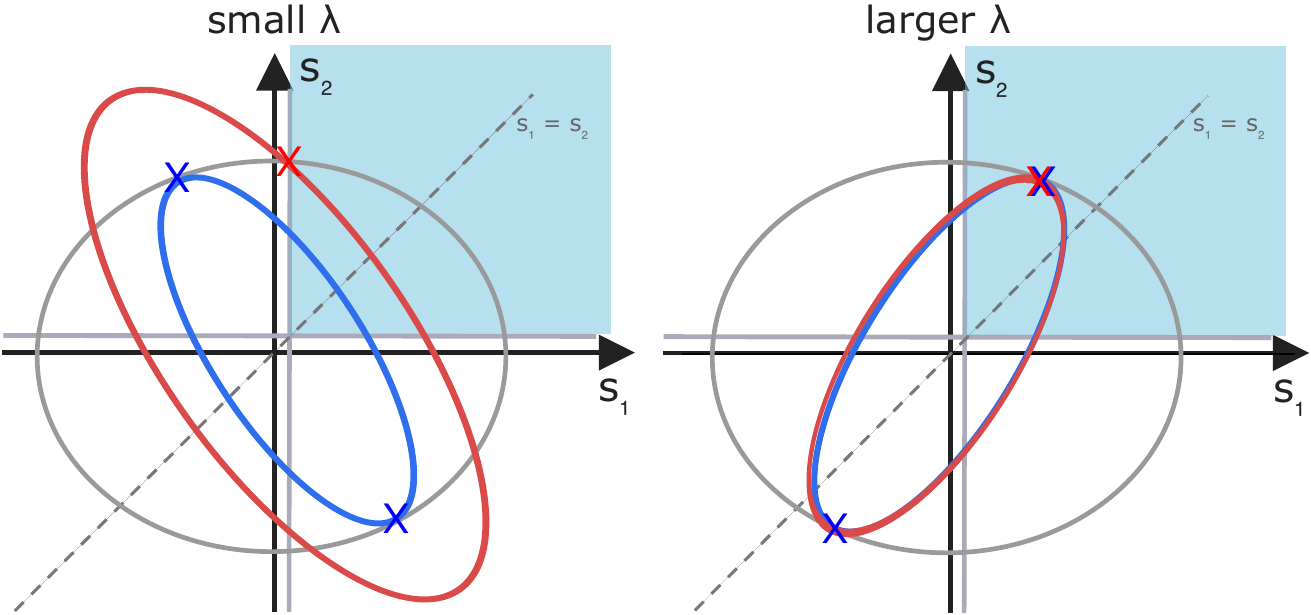}
\caption{Schematic two-dimensional geometry of regularization-induced
positivity. The gray curve represents the exact normalization constraint
(a circle after whitening), while the blue and red curves are objective
level sets at the relaxed and positivity-constrained optimal values,
respectively. For small \(\lambda\) (left), the relaxed optimum (blue cross) may lie
outside the positive orthant and the constrained optimum (red cross) may approach the positivity boundary.
For sufficiently large \(\lambda\) (right), the level sets are
increasingly aligned with the constant-slope direction, and the two
optimal values, and hence the corresponding optimal level sets, can
coincide.}
\label{fig:regularization_geometry}
\end{figure}

We next study why adjacent-slope regularization can make the positivity
relaxation increasingly tight. Recall that
\(H_\lambda(\widehat A)=H_0(\widehat A)+\lambda R\), where
\(R=\blkdiag(R_1,\ldots,R_N)\succeq0\) and
\(\ker(R_i)=\operatorname{span}\{\1\}\).
Thus, increasing \(\lambda\) gradually intensifies the penalty on directions orthogonal to
componentwise constant-slope vectors.

Figure~\ref{fig:regularization_geometry} gives a two-dimensional schematic
interpretation. For small values of \(\lambda\), a global optimizer of the
positivity-relaxed problem may lie in an orthant different from the one where
all slope components are positive. As a result, the optimizer of the original
monotone problem may occur on the boundary of the positive orthant, with one or more slope components at the positivity floor. As \(\lambda\) increases, the
adjacent-slope regularizer progressively reshapes the quadratic objective so
that its level sets become increasingly elongated along the constant-slope
direction. In the two-dimensional representation of
Fig.~\ref{fig:regularization_geometry}, this direction is \(s_1=s_2\).
Under the conditions stated below, one global optimizer of the relaxed
problem eventually lies in the positive orthant, up to the unavoidable
global sign ambiguity. The positivity constraint is then inactive at the
optimal value, and the relaxed and original problems share a global
optimizer.

For each component, define the exact-normalized constant-slope vector
\begin{equation}
\bar s_i
\triangleq
c_i\1,
\qquad
c_i
\triangleq
\sqrt{\frac{T}{\1^\top G_i\1}},
\label{eq:icassp_constant_slope_point}
\end{equation}
and stack these vectors into
\(\bar s=[\bar s_1^\top,\ldots,\bar s_N^\top]^\top\).

\textbf{Proposition 2 (eventual interior positivity).}
\emph{Assume \(G_i\succ0\) and \(c_i>\varepsilon\) for every component.
Then the global optimizers of the monotone problem
\eqref{eq:icassp_positive_qcqp} satisfy
\begin{equation}
\sup_{s^\star\in
\arg\min P_{=,+}(\lambda)}
\|s^\star-\bar s\|_2
\longrightarrow 0,
\qquad
\lambda\rightarrow\infty.
\label{eq:icassp_eventual_positivity_limit}
\end{equation}
Consequently, for all sufficiently large \(\lambda\), every global monotone
optimizer lies strictly above the slope floor.}

The result follows because the exact-normalization constraints are compact
when \(G_i\succ0\), whereas comparison with the zero-regularization-energy
point \(\bar s\) forces the regularization energy of any globally minimizing
sequence to vanish as \(\lambda\) grows. Every limiting optimizer must
therefore lie in \(\ker(R)\); exact normalization and positivity then select
\(\bar s\).

The preceding result concerns the monotone problem itself. To establish when
positivity also becomes irrelevant to its optimal value, consider the
zero-regularization-energy sign patterns
\begin{equation}
s(\sigma)
\triangleq
\begin{bmatrix}
\sigma_1 c_1 \1^\top &
\cdots &
\sigma_N c_N \1^\top
\end{bmatrix}^{\top},
\qquad
\sigma_i\in\{-1,+1\},
\label{eq:icassp_sign_pattern_vector}
\end{equation}
and define
\begin{equation}
h(\sigma)
\triangleq
s(\sigma)^\top
H_0(\widehat A)
s(\sigma).
\label{eq:icassp_sign_pattern_cost}
\end{equation}

\begin{figure*}[!t]
    \centering
    \includegraphics[width=0.32\textwidth]{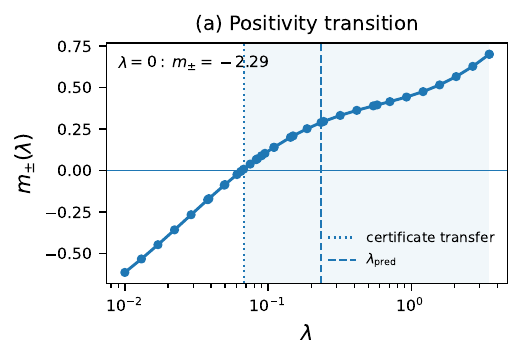}\hfill
    \includegraphics[width=0.32\textwidth]{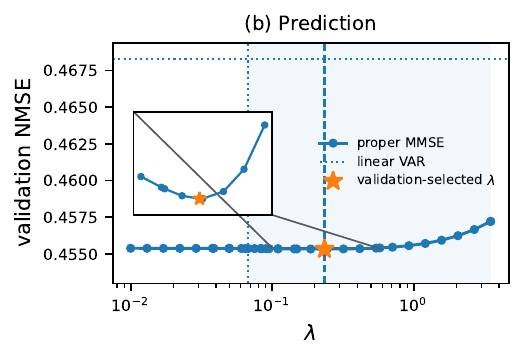}\hfill
    \includegraphics[width=0.32\textwidth]{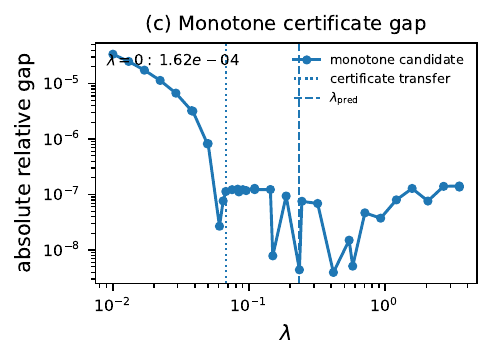}
    \caption{Fixed-\(\widehat A\) regularization path.
    (a) Sign-oriented minimum slope \(m_{\pm}(\lambda)\). The dotted vertical
    line marks the first tested regularization value for which the relaxed
    optimizer can be globally sign-oriented into the monotone feasible set
    and the standard certificate transfers; the dashed line marks the
    prediction-selected value \(\lambda_{\rm pred}\).
    (b) Validation NMSE in the observation domain using the proper MMSE
    predictor, together with an observed-domain linear VAR baseline. The star
    identifies the validation-selected regularization value, and the inset
    magnifies the shallow minimum of the validation curve.
    (c) Absolute relative gap between the best monotone candidate and the
    standard equality-dual lower bound. The gap decreases sharply as
    regularization increases and coincides with the relaxed certificate gap
    once the relaxed optimizer can be globally sign-oriented into the
    monotone feasible set.}
    \label{fig:icassp_regularization_path}
\end{figure*}

\textbf{Proposition 3 (eventual value-inactivity).}
\emph{Under the assumptions of Proposition~2, suppose additionally that
\begin{equation}
h(\1)
<
h(\sigma),
\qquad
\forall \,
\sigma\notin \{\1,-\1\}.
\label{eq:icassp_sign_selection_condition}
\end{equation}
Accounting for the global sign symmetry, verifying this condition requires
checking \(2^{N-1}\) sign patterns. This is inexpensive for the small and
moderate dimensions considered here (\(N=5\) in Sec.~\ref{sec:experiments}),
but becomes exponential in \(N\).
Then, for all sufficiently large \(\lambda\), the equality-normalized relaxed
problem has a global optimizer that can be mapped into the monotone feasible
set by a global sign reversal, and
\begin{equation}
p_=^\star(\widehat A,\lambda)
=
p_{=,+}^\star(\widehat A,\lambda).
\label{eq:icassp_eventual_value_inactivity}
\end{equation}
}

Thus, sufficiently strong regularization can make positivity irrelevant to
the optimal value. If the corresponding relaxed optimizer also closes the
dual gap of Sec.~\ref{sec:certificate}, its standard dual certificate
transfers directly to the original monotone inverse-map problem. This
mechanism should not be confused with automatic exactness of the
semidefinite relaxation: value-inactivity concerns the positivity constraint,
whereas SDP exactness must still be verified by the dual gap.

\section{Numerical Results}
\label{sec:experiments}

We illustrate the fixed-dynamics certification mechanism on a synthetic
post-nonlinear VAR process with \(N=5\) variables and VAR order \(P=2\).
The componentwise observation maps are monotone and nonlinear, and the latent
innovations are Gaussian. We use \(5000\) training samples, \(5000\)
validation samples, and an independent test trajectory of length \(5000\).
Each inverse observation map is represented by a monotone PWL function with
\(24\) internal knots.

To obtain the fixed dynamics used in the experiment, we first run the joint
PNL-VAR estimator over the candidate regularization values and select the
model according to validation prediction error. We retain the VAR matrices
\(\widehat A\) from the selected model and, for the certification experiment,
keep them fixed while varying only \(\lambda\) in
\(H_\lambda(\widehat A)=H_0(\widehat A)+\lambda R\).
Thus, the global-optimality statements below concern the inverse-map problem
conditional on this \(\widehat A\), rather than the preceding joint
estimation stage.

For each \(\lambda\), the relaxed fixed-\(\widehat A\) problem is solved
from multiple equality-feasible initializations, including sign-flipped and
random initializations. We use \(\varepsilon=10^{-6}\) as the monotonicity
floor and declare numerical certification only after verifying the
normalization constraints, dual feasibility, and the primal--dual gap.

The frozen instance satisfies the assumptions of
Sec.~\ref{sec:eventual_positivity}:
\begin{align}
    \min_i\lambda_{\min}(G_i)
    &=3.90\times10^{-2}>0,\\
    \min_{\sigma\notin\{\1,-\1\}}
    \bigl[h(\sigma)-h(\1)\bigr]
    &=1.32\times10^{-2}>0.
    \label{eq:icassp_numerical_assumptions}
\end{align}

For every \(\lambda\), we retain the best multistart candidate
\(s^{\rm rel}(\lambda)\) for the positivity-relaxed problem and solve the
standard dual \eqref{eq:icassp_equality_dual}. To measure whether the relaxed
solution can be oriented into the positive orthant, we use
\begin{equation}
    m_{\pm}(\lambda)
    \triangleq
    \max_{\tau\in\{-1,+1\}}
    \min_j \tau s_j^{\rm rel}(\lambda).
    \label{eq:icassp_mpm}
\end{equation}
Thus, \(m_{\pm}(\lambda)>\varepsilon\) implies that either
\(s^{\rm rel}\) or \(-s^{\rm rel}\) satisfies the monotonicity constraint.
The relaxed candidate closes the standard equality-dual gap throughout the
reported path to numerical precision: the largest absolute relative gap is
\(1.43\times10^{-7}\).

Figure~\ref{fig:icassp_regularization_path} summarizes the resulting
regularization path. For small \(\lambda\), the globally certified relaxed
optimizer lies outside the positive orthant up to global sign. As
regularization increases, the sign-oriented margin \(m_{\pm}\) rises and
crosses the positivity threshold between \(\lambda=0.06449\) and
\(0.0675\). At the same time, the gap between the best monotone candidate and
the standard equality-dual lower bound decreases rapidly toward numerical
precision. At \(\lambda=0.0675\), the relaxed optimizer can itself be
globally sign-oriented into the monotone feasible set, so the certificate
for the relaxed problem transfers directly to the original monotone
inverse-map problem. The experiment therefore illustrates the distinction
between dual certification and regularization-induced positivity described in
Sec.~\ref{sec:eventual_positivity}.

Although the gap between the best monotone candidate and the standard
equality-dual lower bound is already small at \(\lambda=0\), this does not
mean that the positivity constraint is negligible. The corresponding relaxed
global optimizer is strongly nonmonotone, with
\(m_{\pm}(0)\approx-2.3\). Thus, weak regularization leaves directions in
slope space along which a substantial violation of monotonicity produces only
a small change in the latent prediction objective. Objective closeness to the
dual bound and feasibility with respect to monotonicity are therefore distinct
diagnostics.

Importantly, certificate transfer occurs well before the strongly regularized
regime in which the inverse maps are driven close to the constant-slope
subspace and prediction begins to deteriorate. Thus, the observed
certification transition is not merely a consequence of forcing the inverse
maps to become affine.

The validation criterion selects
\(\lambda_{\rm pred}=0.2342\), within the certified monotone regime.
At this point, \(m_{\pm}=0.2890\) and the absolute relative dual gap is
\(4.4\times10^{-9}\). The proper observation-domain MMSE predictor attains a
validation NMSE of \(0.4553\), compared with \(0.4683\) for a linear VAR
fitted directly to the observations. On the independent test trajectory, the
corresponding values are \(0.4557\) and \(0.4706\), respectively. In
contrast, the plug-in predictor gives NMSEs \(0.4942\) and \(0.4946\) on
validation and test data, respectively, both above the linear-VAR baseline.
This illustrates the importance of evaluating prediction after taking the
nonlinear conditional expectation rather than simply applying the observation
map to the latent conditional mean.


\section{Conclusion}
\label{sec:conclusion}

We formulated fixed-dynamics inverse-map estimation in PNL-VAR models as a
structured nonconvex QCQP and used its semidefinite dual to obtain
a posteriori certificates of global optimality. We showed that adjacent-slope
regularization can render positivity inactive at the optimal value, allowing
a certificate for the relaxed problem to transfer to the monotone one; the
experiments exhibit this transition and place the prediction-selected
solution in the certified regime. Certificate transfer occurs before the
strongly regularized near-affine regime while retaining a prediction
advantage over the linear VAR baseline. These guarantees remain conditional
on fixed VAR matrices; joint certification and broader innovation models are
left for future work.

%

\bibliographystyle{IEEEbib}
\bibliography{bib_icassp}

@article{polik2007survey,
  author  = {I. P{\'o}lik and T. Terlaky},
  title   = {A Survey of the {S}-Lemma},
  journal = {SIAM Rev.},
  volume  = {49},
  number  = {3},
  pages   = {371--418},
  year    = {2007},
  doi     = {10.1137/S003614450444614X}
}

@article{luo2010semidefinite,
  author  = {Z.-Q. Luo and W.-K. Ma and A. M.-C. So and Y. Ye and S. Zhang},
  title   = {Semidefinite Relaxation of Quadratic Optimization Problems},
  journal = {IEEE Signal Process. Mag.},
  volume  = {27},
  number  = {3},
  pages   = {20--34},
  year    = {2010},
  doi     = {10.1109/MSP.2010.936019}
}

@article{beck2006strong,
  author  = {A. Beck and Y. C. Eldar},
  title   = {Strong Duality in Nonconvex Quadratic Optimization with Two Quadratic Constraints},
  journal = {SIAM J. Optim.},
  volume  = {17},
  number  = {3},
  pages   = {844--860},
  year    = {2006},
  doi     = {10.1137/050644471}
}

@article{luo2007approximation,
  author  = {Z.-Q. Luo and N. D. Sidiropoulos and P. Tseng and S. Zhang},
  title   = {Approximation Bounds for Quadratic Optimization with Homogeneous Quadratic Constraints},
  journal = {SIAM J. Optim.},
  volume  = {18},
  number  = {1},
  pages   = {1--28},
  year    = {2007},
  doi     = {10.1137/050642691}
}

@article{taleb1999source,
  author  = {A. Taleb and C. Jutten},
  title   = {Source Separation in Post-Nonlinear Mixtures},
  journal = {IEEE Trans. Signal Process.},
  volume  = {47},
  number  = {10},
  pages   = {2807--2820},
  year    = {1999},
  doi     = {10.1109/78.790661}
}

@article{lipp2016variations,
  author  = {T. Lipp and S. Boyd},
  title   = {Variations and Extension of the Convex--Concave Procedure},
  journal = {Optim. Eng.},
  volume  = {17},
  number  = {2},
  pages   = {263--287},
  year    = {2016}
}

@book{lutkepohl2005,
  author    = {H. L{\"u}tkepohl},
  title     = {New Introduction to Multiple Time Series Analysis},
  publisher = {Springer},
  year      = {2005}
}

@article{wills2011blind,
  author  = {A. Wills and T. B. Sch{\"o}n and L. Ljung and B. Ninness},
  title   = {Blind Identification of Wiener Models},
  journal = {IFAC Proc. Vol.},
  volume  = {44},
  number  = {1},
  pages   = {5597--5602},
  year    = {2011}
}

@article{vanvaerenbergh2013blind,
  author  = {S. Van Vaerenbergh and J. V{\'i}a and I. Santamar{\'i}a},
  title   = {Blind Identification of {SIMO} Wiener Systems Based on Kernel Canonical Correlation Analysis},
  journal = {IEEE Trans. Signal Process.},
  volume  = {61},
  number  = {9},
  pages   = {2219--2230},
  year    = {2013}
}

@inproceedings{lopez2021explainable,
  author    = {L. M. Lopez-Ramos and K. Roy and B. Beferull-Lozano},
  title     = {Explainable Nonlinear Modelling of Multiple Time Series with Invertible Neural Networks},
  booktitle = {Proc. Int. Conf. Intelligent Technologies and Applications},
  pages     = {17--30},
  year      = {2021}
}

@inproceedings{roy2022joint,
  author    = {K. Roy and L. M. Lopez-Ramos and B. Beferull-Lozano},
  title     = {Joint Learning of Topology and Invertible Nonlinearities from Multiple Time Series},
  booktitle = {Proc. 2nd Int. Seminar Machine Learning, Optimization, and Data Science (ISMODE)},
  pages     = {483--488},
  year      = {2022}
}

@article{roy2023efficient,
  author  = {K. Roy and L. M. Lopez-Ramos and B. Beferull-Lozano},
  title   = {Efficient Interpretable Nonlinear Modeling for Multiple Time Series},
  journal = {arXiv preprint arXiv:2309.17154},
  year    = {2023}
}

@book{boyd2004convex,
  author    = {S. Boyd and L. Vandenberghe},
  title     = {Convex Optimization},
  publisher = {Cambridge University Press},
  year      = {2004}
}

@book{giri2010block,
  editor    = {F. Giri and E.-W. Bai},
  title     = {Block-Oriented Nonlinear System Identification},
  series    = {Lect. Notes Control Inf. Sci.},
  volume    = {404},
  publisher = {Springer},
  year      = {2010},
  doi       = {10.1007/978-1-84996-513-2}
}

@article{kettenring1971canonical,
  author  = {J. R. Kettenring},
  title   = {Canonical Analysis of Several Sets of Variables},
  journal = {Biometrika},
  volume  = {58},
  number  = {3},
  pages   = {433--451},
  year    = {1971},
  doi     = {10.1093/biomet/58.3.433}
}

@article{fu2017scalable,
  author  = {X. Fu and K. Huang and M. Hong and N. D. Sidiropoulos and A. M.-C. So},
  title   = {Scalable and Flexible Multiview {MAX-VAR} Canonical Correlation Analysis},
  journal = {IEEE Trans. Signal Process.},
  volume  = {65},
  number  = {16},
  pages   = {4150--4165},
  year    = {2017},
  doi     = {10.1109/TSP.2017.2698365}
}

@article{ai2011new,
  author  = {W. Ai and Y. Huang and S. Zhang},
  title   = {New Results on Hermitian Matrix Rank-One Decomposition},
  journal = {Math. Program.},
  volume  = {128},
  number  = {1--2},
  pages   = {253--283},
  year    = {2011},
  doi     = {10.1007/s10107-009-0304-7}
}

@article{wang2022tightness,
  author  = {A. L. Wang and F. K{\i}l{\i}n{\c{c}}-Karzan},
  title   = {On the Tightness of {SDP} Relaxations of {QCQP}s},
  journal = {Math. Program.},
  volume  = {193},
  number  = {1},
  pages   = {33--73},
  year    = {2022},
  doi     = {10.1007/s10107-020-01589-9}
}

@article{zazo2021strong,
  author  = {J. Zazo and S. Zazo},
  title   = {Strong Duality in Nonconvex Quadratic Problems with Separable Quadratic Constraints},
  journal = {arXiv preprint arXiv:2111.06490},
  year    = {2021}
}

\end{document}